\documentclass{article}
\usepackage[utf8]{inputenc}

\usepackage{amsthm}
\usepackage{amsfonts} 
\usepackage{amsmath}
\usepackage{mathtools}
\usepackage{bbold}
\usepackage{tikz}
\usepackage[hidelinks]{hyperref}
\usepackage{cleveref}

\usepackage{url}
\theoremstyle{definition}

\theoremstyle{plain}
\newtheorem{theorem}{Theorem}[section]
\newtheorem{lemma}[theorem]{Lemma}

\theoremstyle{remark}

\makeatletter
\@ifdefinable\skpt{\def\skpt#1\skpt{}}{}
\makeatother

\makeatletter
\newcommand\incircbin
{%
    \mathpalette\@incircbin
}
\newcommand\@incircbin[2]
{%
    \mathbin%
    {%
        \ooalign{\hidewidth$#1#2$\hidewidth\crcr$#1\bigcirc$}%
    }%
}
\newcommand{\olor}{\incircbin{\lor}}
\makeatother

\title{$\Delta_2^{\text{P}}$-completeness of some robust disjoint selection problems}
\author{Antoine Lhomme}

\begin{document}
\date{}
\maketitle

\begin{abstract}

The complexity class $\Delta_2^{\text{P}}$ (also noted $\text{P}^{\text{NP}}$ or $\text{P}^{\text{SAT}}$) corresponds to problems which are decidable in polynomial time by a Turing machine that has access to an NP oracle. We propose a class of combinatorial problems, robust disjoint selection problems, in which one must provide an unknown number of disjoint solutions, with the objective to minimize regret with respect to the exact number of solutions needed. We show how some specific problems of this class are $\Delta_2^{\text{P}}$-complete.

\end{abstract}

\section{Introduction}

The complexity class NP has been studied extensively; yet some computational problems are believed to be harder than NP. The polynomial hierarchy introduced by \cite{STOCKMEYER19761} has been proposed as a categorization of problems harder than NP. The polynomial hierarchy is defined as classes $\Delta_k^{\text{P}}, \Sigma_k^{\text{P}}, \Pi_k^{\text{P}}$ for $k\geq 0$, where $\Delta_0^{\text{P}} = \Sigma_0^{\text{P}}=\Pi_0^{\text{P}} = \text{P}$ and:

\begin{itemize}
    \item $\Delta_{k+1}^{\text{P}} = {\text{P}}^{\Sigma_k^{\text{P}}}$
    \item $\Sigma_{k+1}^{\text{P}} = {\text{NP}}^{\Sigma_k^{\text{P}}}$
    \item $\Pi_{k+1}^{\text{P}} = \text{co-NP}^{\Sigma_k^{\text{P}}}$
\end{itemize}

In the above construction, ${\text{P}}^{\Sigma_k^{\text{P}}}$ corresponds to the set of decision problems that can be solved in polynomial time by a deterministic Turing machine which may use an oracle to solve in $O(1)$ time any $\Sigma_k^{\text{P}}$ problem. The class ${\text{NP}}^{\Sigma_k^{\text{P}}}$ is the set of decision problems that can be solved in polynomial time by a non-deterministic Turing machine that has access to a $\Sigma_k^{\text{P}}$ oracle and that has a polynomial certificate for yes-answers. Similarly, the class $\text{co-NP}^{\Sigma_k^{\text{P}}}$ is the set of decision problems that can be solved in polynomial time by a non-deterministic Turing machine with access to a $\Sigma_k^{\text{P}}$ oracle and that has a polynomial certificate for no-answers. Remark that the certificate in the last two definitions only certifies the execution of the non-deterministic Turing machine, and not the answer provided by the oracle. Naturally, $\Delta_k^{\text{P}} \subseteq \Sigma_k^{\text{P}}$.

The class $\Sigma_{2}^{\text{P}}$ notably corresponds to problems of the form: does there exists $x$ such that for any $y$, some polynomial-time checkable property $P(x,y)$ holds? Many robust optimization problems can be expressed in such a form, as developed by \cite{Woeginger2021}.

We are interested here in the class $\Delta_2^{\text{P}}$, \textit{i.e.}, the class of all problems computable in polynomial time with access to an NP-oracle. This class is not as well understood as its more famous neighbors NP and $\Sigma_{2}^{\text{P}}$. The class $\Delta_2^{\text{P}}$ is harder than NP as it clearly contains NP: any NP problem can be solved in polynomial time with an NP-oracle, simply by asking said oracle to solve the NP problem. Yet it seems that there is a significant gap between $\Delta_2^{\text{P}}$ and $\Sigma_{2}^{\text{P}}$.

Naturally, we are interested in complete problems for this class; that is, problems that are member of this class and such that any problem in $\Delta_2^{\text{P}}$ can be reduced to it. A problem proven to be $\Delta_2^{\text{P}}$-complete is, most likely, unable to be written as a single Integer Linear Program, for that would prove $\Delta_2^{\text{P}} = \text{NP}$. 
The following problems are known to be $\Delta_2^{\text{P}}$-complete:

\vspace{0.5cm}

\textbf{MAX SAT ODD} (Introduced by \cite{KRENTEL1988490})

Input: A boolean formula $\phi$ over variables $(x_1, \dots, x_n)$.

Output: Yes iff $x_n = 1$ in the lexicographical maximum satisfying truth assignment of $\phi$.

\vspace{0.5cm}

\textbf{Uniquely Optimal Traveling Salesman Problem} (Introduced by \cite{Papadimitriou1984})

Input: A graph with a distance labeled on each edge.

Output: Yes iff there exists a unique tour of all the vertices that is minimizing the length of the tour.

\vspace{0.5cm}

\textbf{Deterministic SAT (DSAT)} (Introduced by \cite{Papadimitriou1984})

Input: A \textit{deterministic} boolean formula and a set of boolean formulas corresponding to oracle questions.

Output: Yes iff the deterministic formula can be satisfied, with some variables being equivalent to the satisfiability of the formulas corresponding to the oracle questions.

\vspace{0.5cm}

The DSAT problem will notably be explained in detail later on.

The class of problems solvable in polynomial time with access to an NP-oracle may be further characterized by the number of oracle questions that are asked. It seems that problems asking $O(log(n))$ oracle questions and problems asking $O(n)$ oracle questions are in different complexity classes, where $n$ is the binary size of the input. This idea was developed by \cite{KRENTEL1988490}: he proposed notations ${\text{P}}^{\text{SAT}}[z(n)]$ to define the complexity class of problems solvable in polynomial time with at most $z(n)$ calls to an NP (equivalently SAT) oracle. Notably, the class $\Delta_2^{\text{P}}$ class corresponds to ${\text{P}}^{\text{SAT}}[n^{O(1)}]$. The following problem was shown by \cite{KRENTEL1988490} to be complete in ${\text{P}}^{\text{SAT}}[log(n)]$:

\vspace{0.5cm}

\textbf{MAX CLIQUE SIZE ODD}

Input: A graph.

Output: Yes iff the largest clique has odd size.

\vspace{0.5cm}

Membership of this problem to the class ${\text{P}}^{\text{SAT}}[log(n)]$ may be observed as the size of the largest clique can be determined with only $O(log(n))$ oracle calls where $n$ is the size of the graph. Each call may ask an NP question of the form ``is the largest clique larger than some value'', essentially doing a binary search.

To further clarify the structure of the complexity classes ${\text{P}}^{\text{SAT}}[z(n)]$, \cite{KRENTEL1988490} proposes to study what he defines as \textit{optimization functions}, or $\text{OptP}$ functions. 
Such functions correspond to \textit{optimization} problems rather than \textit{decision} problems: in a decision problem, such as a MAX-CLIQUE decision problem, one asks if the size of the largest clique is at least some number $t$. 
The corresponding $\text{OptP}$ function takes a graph as input and outputs directly the size of the largest clique. 
Such functions are defined through NP \textit{metric Turing machines} which are non-deterministic Turing machines, bounded polynomially in time, where each branch writes a binary number. 
The term $\textbf{opt}^N(x)$ for such a machine $N$ is the largest value over all branches of $N$ on input $x$, with $|x|$ being the size of $x$. 
Formally, a function $f$ is in $\text{OptP}$ if $f(x) = \textbf{opt}^N(x)$ for some NP metric Turing machine $N$. 
Furthermore, $f$ is in the class $\text{OptP}[z(n)]$ if $f$ is in $\text{OptP}$ and for any $x$, the binary length $|f(x)|$ of $f(x)$ is bounded by $z(|x|)$ for any $x$: the number of bits required to write the output of $f$ is of importance.

If $f\in \text{OptP}$ takes as input a knapsack instance and outputs the maximum value of the instance, it requires $O(n)$ bits to do so where $n$ is the binary size of the knapsack instance. If $g\in \text{OptP}$ takes as input a graph and outputs its maximum clique, it only requires $O(log(n))$ bits to do so, thus $g\in \text{OptP}[O(log(n))]$. Most interestingly, there is also a notion of completeness for classes $\text{OptP}[O(n)]$ and $\text{OptP}[O(log(n))]$: so while the knapsack and max clique decision problems are both NP-complete, they stand in different classes in terms of optimization functions.

This characterization means that with an oracle that gives binary answers, one requires $z(n)$ oracle calls to determine the exact value of the output of a function in $\text{OptP}[z(n)]$, as each oracle answer essentially determines one bit. The following pair of theorems by \cite{KRENTEL1988490} characterizes clearly the structure of $\text{P}^{\text{SAT}}[z(n)]$. The first theorem proves that every $\text{P}^{\text{SAT}}[z(n)]$ problem can be expressed as an optimization problem $g$, on the output of which a polynomial computation $P$ is applied.
\begin{theorem}[\cite{KRENTEL1988490}]
    $L\in \text{P}^{\text{SAT}}[z(n)]$ iff $L = \{x\;|\;P(x, g(x))\}$, where $g~\in~\text{OptP}[z(n)]$ and $P$ is a property computable in polynomial time.
\end{theorem}

Even if $g$ is complete for $\text{OptP}[z(n)]$, the set $\{x\;|\;P(x, g(x))\}$ is not necessarily complete for $ \text{P}^{\text{SAT}}[z(n)]$ as $P$ could be trivial (for instance, by always being false). The following theorem shows that it is however possible to construct $P$ so that $\{x\;|\;P(x, g(x))\}$ is complete:

\begin{theorem}[\cite{KRENTEL1988490}]
    If $g$ is complete for $\text{OptP}[O(n)]$, then there is a property computable in polynomial $P$ time such that $\{x\;|\;P(x, g(x))\}$ is complete for $\Delta_2^{\text{P}}$.
\end{theorem}

It does not seem that these results may be improved without going into the details of $P$ and $g$. This paper proposes a specific problem structure, \textit{robust disjoint selection problems}, for which some problems are complete in $\Delta_2^{\text{P}}$.

\subsection{Robust Disjoint Selection problems}

We are interested in robust decision problems of a specific form. This paper aims to prove that some problems of that form are complete in the class $\Delta_2^{\text{P}}$. This work is inspired by \cite{GruneWulf2025} which propose frameworks to prove the completeness of some structures of combinatorial problems into the class $\Sigma_2^{\text{P}}$. In their paper, combinatorial decision problems are modeled as \textit{selection} problems: a solution for a selection problem is a subset of elements verifying a polynomial time checkable property, and it has a score computable in polynomial time. For instance, a solution to a max clique problem is a set of vertices that form a clique, its score is the size of that clique; a solution to a traveling salesman problem is a set of edges that form a tour, and its score is the length of the tour; a solution to a knapsack is a set of items that fit into a knapsack, with its score being the sum of values of the selected items. Note that viewing combinatorial problems as selection problems is not always straightforward: integer linear programming, for instance, may be viewed as a selecting pairs of variable and value.

We aim to study the complexity of what we define as Robust Disjoint Selection problems; such problems are \textit{selection} problems, in that one must select several elements from a set. However, several solutions (sets of elements) must be chosen. The solutions must be \textit{disjoint}, in that no single element may appear in distinct solutions. The number of solutions required is unknown; one must provide a \textit{robust} sequence of solutions to minimize the \textit{regret}. Let $OPT(i)$ be the best possible sum of values of $i$ disjoint solutions. The regret of a sequence of solutions is defined as the worst case difference over $i$ between $OPT(i)$ and the sum of the values of the first $i$ solutions.
Naturally, the objective is to minimize regret.

As an example of such problems, consider the following decision problem.

You own a finite stock of $n$ items, each defined by a weight $w_j$ and a value $v_j$, that you are trying to sell in a nearby city. Each day, you may fill your backpack that has capacity $C$ and travel to the city to sell your goods. However, an epidemic will strike the city which will be closed after an unknown number of days, and you will not be able to sell any of your remaining goods anymore. You aim to minimize \textit{regret}, that is the difference between the optimal values of items you could have sold knowing the exact day $i$ the city closes, written as $OPT(i)$, and the sum of the values of items you sold. The decision problem is hence: if there is a packing of the goods into a sequence of knapsacks so that regardless of the actual number of days items are sold, the regret is at most $t$? We call this problem Robust Disjoint Knapsack (RD-KNAPSACK). Formally:

\textbf{RD-KNAPSACK}

Let $(C, M, n, k, t)\in\mathbb N^5$ and $(w_1, v_1, \dots, w_n, v_n)\in \mathbb N^{2n}$.

Let us call a subset $P\subseteq \{1, \dots, n\}$ \textit{feasible} if it verifies $\sum_{i\in P} w_i \leq C$.

Does there exists $(P_1, \dots, P_k)$ disjoint and feasible so that:

$$\forall \;1\leq i \leq k,\; \underbrace{\underbrace{\sup_{\substack{(P_1', \dots P_i') \text{ disjoint} \\ \text{and feasible}}}\; \sum_{1 \leq j \leq i}\; \sum_{l\in P_j'} v_l}_{OPT(i)} - \sum_{1 \leq j \leq i} \; \sum_{l\in P_j} v_l}_{\text{regret}}\; \leq\; t$$

\vspace{0.5cm}

Consider the following instance of RD-KNAPSACK, with a knapsack capacity of $C=9$, up to $M=2$ knapsacks, $n=5$ items and $t=0$. The item weights are $w_1 = 4, w_2 = 4, w_3 = 5, w_4 = 3, w_5 = 2$ and the values are $v_1 = 3, v_2 = 3, v_3 = 1, v_4 = 1, v_5 = 1$.

\begin{figure}
    \center
\begin{tikzpicture}[
  item/.style={draw=black, thick,
               align=center, font=\small},
  label/.style={font=\small}
]
\def\H{1.1}

\node[label, anchor=east] at (-0.2,0.5) {Knapsack 1};
\draw[thick] (0,0) rectangle (9,1);
\draw[thick, fill=blue!35] (0,0) rectangle (4,1);
\node[label, anchor=east] at (2.2,0.5) {$3$};
\draw[thick, fill=blue!35] (4,0) rectangle (8,1);
\node[label, anchor=east] at (6.2,0.5) {$3$};

\end{tikzpicture}
\caption{An optimal packing of the items into a single knapsack of capacity 9. Blue items have both a weight of 4. The number indicated in each box represents the value of the item.}
\label{fig:example_RDKNAPSACK_one_knapsack}
\end{figure}
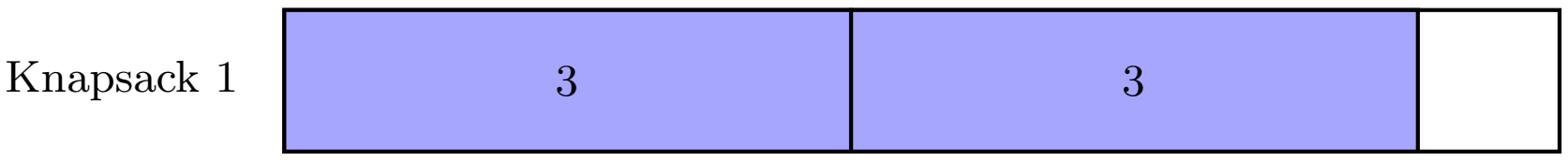

\begin{figure}
    \center
\begin{tikzpicture}[
  item/.style={draw=black, thick,
               align=center, font=\small},
  label/.style={font=\small}
]
\def\H{1.1}

\node[label, anchor=east] at (-0.2,2.5) {Knapsack 1};
\draw[thick] (0,2) rectangle (9,3);
\draw[thick, fill=blue!35] (0,2) rectangle (4,3);
\node[label, anchor=east] at (2.2,2.5) {$3$};
\draw[thick, fill=orange!35] (4,2) rectangle (7,3);
\node[label, anchor=east] at (5.7,2.5) {$1$};
\draw[thick, fill=red!35] (7,2) rectangle (9,3);
\node[label, anchor=east] at (8.2,2.5) {$1$};

% Knapsack 2: items 2 and 5, with unused capacity shown

\node[label, anchor=east] at (-0.2,0.5) {Knapsack 2};
\draw[thick] (0,0) rectangle (9,1);
\draw[thick, fill=blue!35] (0,0) rectangle (4,1);
\node[label, anchor=east] at (2.2,0.5) {$3$};
\draw[thick, fill=yellow!35] (4,0) rectangle (9,1);
\node[label, anchor=east] at (6.7,0.5) {$1$};

\end{tikzpicture}
\caption{An optimal packing of the items into two knapsacks. Blue items have a weight of 4, orange of 3, red of 2 and yellow of 5.}
\label{fig:example_RDKNAPSACK_two_knapsacks}
\end{figure}
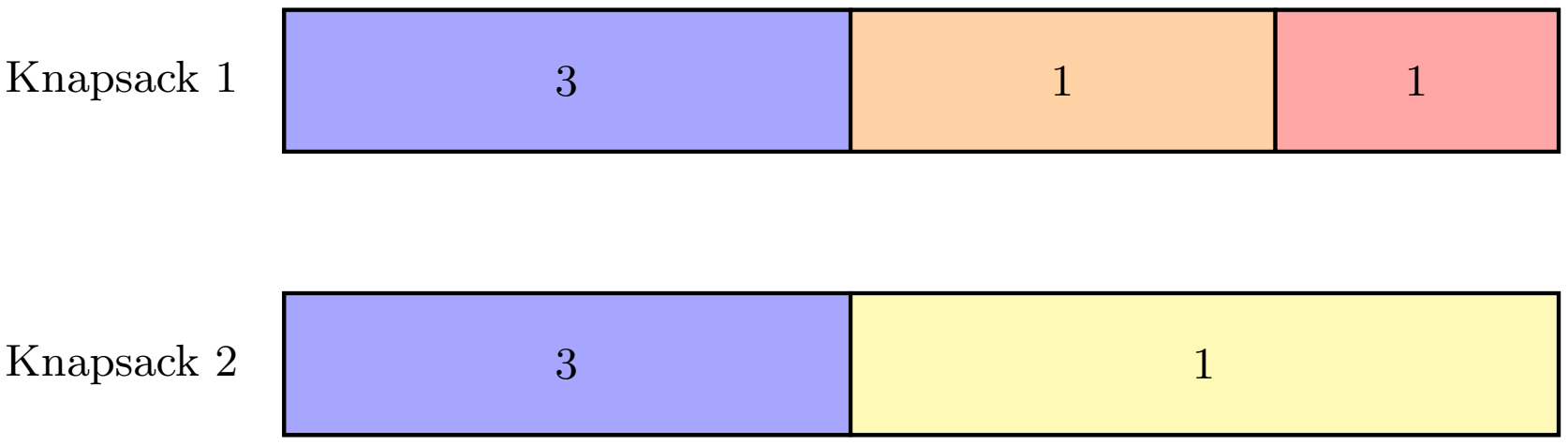

An optimal packing of these items into a single knapsack is to pack items 1 and 2 together for a total value of $OPT(1) = 6$, as shown in \cref{fig:example_RDKNAPSACK_one_knapsack}. An optimal packing of these items into two knapsacks is to pack items 1, 4 and 5 together and items 2 and 3 into the remaining knapsack for a total value of $OPT(2)=9$, as shown in \cref{fig:example_RDKNAPSACK_two_knapsacks}. No solution to the RD-KNAPSACK problem can pack the items into two knapsacks so that the best knapsack has value $OPT(1) = 6$ and the two knapsacks have total value $OPT(2) = 9$: the regret for the robust problem is at least 1.

More generally, consider a selection problem $P$ where a set of elements from a universe $U$ must be chosen. There is a polynomial time checkable property $F$ on subsets of $U$, representing \textit{feasibility} of a solution. Any set of elements $S\subseteq 2^U$ such that $F(S)$ is true is assigned a value $v(S)$, computable in polynomial time which is aimed to be maximized. Remark that deciding if there is a feasible $S$ such that $v(S)$ is greater than some value is a NP problem. Let $(k, t)\in \mathbb N^2$. The robust disjoint selection problem RD-$P$ is defined as:

\textbf{RD-$P$}

Are there $k$ disjoint feasible subsets $S_1, \dots, S_k$ of $U$ such that:

$$\forall \;1\leq i \leq k,\; \underbrace{\underbrace{\sup_{\substack{(S_1', \dots, S_i')\text{ disjoint}\\\text{and feasible}}}\;\sum_{1\leq j \leq i} v(S_j')}_{OPT(i)}\; - \sum_{1 \leq j \leq i} v(S_j)}_{\text{regret}} \leq t $$

We aim to study the complexity of such problems; more specifically, we aim to show that RD-$P$ can be complete in the class $\Delta_2^{\text{P}}$. Showing membership can be established as follows:

\begin{theorem}\label{thm:RDP_in_Delta}
    Let $P$ be a selection problem such the problem of deciding if there exists $S\subseteq 2^U$ such that $F(S)$ is true and $v(S) \geq l$ for some $l\in\mathbb N$ is in \text{NP}.

    Then RD-$P$ is in the class $\Delta_2^{\text{P}}$.

    Furthermore, if the functions $(OPT(i))$ for $1 \leq i \leq k$ are in the class $\text{OptP}[log(n)]$ then for fixed $k$, RD-$P$ is in the class $\Theta_2^{\text{P}} = \text{P}^{\text{SAT}}[O(log(n))]$.
\end{theorem}

\begin{proof}
    Computing $OPT(1), \dots, OPT(k)$ can be done with a polynomial number of questions to an NP oracle by performing a binary search on each value $OPT(i)$. Once these values have been determined, the remaining problem is in NP and may hence be solved through asking another oracle question. Hence, there is a polynomial time algorithm with access to an NP oracle that solves RD-$P$.

If determining $OPT(i)$ only requires a logarithmic number of oracle questions and $k$ is fixed, then only a logarithmic number of questions to the oracle need to be asked in the algorithm given above.
\end{proof}

The $\Delta_2^{\text{P}}$-hardness of RD-$P$ problems depends on the underlying problem $P$ and is established for some specific problems $P$ in the remainder. To show hardness, we perform reductions from the DSAT problem, which has been established to be $\Delta_2^{\text{P}}$-complete.

\subsection{DSAT}
The deterministic satisfiability problem (DSAT) was introduced by \cite{Papadimitriou1984} and shown to be $\Delta_2^{\text{P}}$-complete. This problem tries to be a canonical SAT problem variation that is complete in $\Delta_2^{\text{P}}$. To do so, a DSAT contains $k$ boolean formulas; one is \textit{deterministic} and corresponds to the polynomial computation of a $\Delta_2^{\text{P}}$ problem, and the remaining $k-1$ boolean formulas correspond to the NP questions asked to an oracle. The DSAT problem is defined as follows:

Let $X = \{x_1, \dots, x_{k-1}\}, Y_1, Y_2, \dots, Y_k, Z_1, Z_2, \dots, Z_{k-1}$ be $2k$ disjoint sets of variables.
The variable $x_i$ represents the answer of the oracle to the $i$-th question.
Variables from the set $Y_i$ represent the state of the polynomial computation prior to having asked $i$ questions.
Variables from the set $Z_i$ correspond to intern variables for the $i$-th oracle question.

Let $F_0, F_1, \dots, F_{k-1}$ be $k$ given SAT formulas such that:
\begin{itemize}
\item $F_0$ depends on variables from $X\cup Y_1\cup Y_2\cup \dots\cup Y_k$
\item $F_i$ depends on variables from $Y_i$ and $Z_i$ for $1 \leq i \leq k$
\item $F_0$ is \textit{deterministic} (explained below)
\end{itemize}

The formula $F_0$ models the polynomial part of the computation of a $\Delta_2^{\text{P}}$ machine and must be \textit{deterministic}; that is, $F_0$ consists of a conjunction of the following clauses:
\begin{itemize}
\item For any variable $y\in Y_1 \cup Y_k$, $F_0$ contains either a clause $(y)$ or $(\neg y)$. 
\item For each $1 \leq i \leq j-1$, for each $y\in Y_{i+1}$ there are two sets $C = \{C_n\}$ and $D = \{D_m\}$ of conjunctions of literals from $Y_i \cup \{x_i\}$, so that for any $n$ and any $m$, $(C_n\implies y)$ and $(D_m\implies \neg y)$ are clauses of $F_0$; and for any truth assignment for variables of $Y_i \cup \{x_i\}$ exactly one of the conjunctions in $C\cup D$ is true.
\end{itemize}
The first condition defines the starting and ending configurations of the polynomial computation. The second one allows the determine unambiguously the literals of $Y_{i+1}$ if the truth assignment of the variables from $Y_{i}$ as well as the oracle answer $x_i$ have already been determined.

The DSAT problem is then the following: does there exist truth assignments $(\hat X, \hat Y)$ of the variables from respective sets $X$ and $Y$ such that:
\begin{itemize}
\item $F_0$ is satisfied.
\item For any $1 < i < k$, the variable $x_i$ is true iff the formula $F_i(\hat Y, Z)$ is satisfiable.
\end{itemize}

\textbf{Example of a DSAT instance}

Consider the following DSAT instance with $k = 3$ formulas, so with two oracle questions asked. 

Let $X = \{x_1, x_2\}$, $Y_1 = \{y_1\}$, $Y_2 = \{y_2\}$, $Y_3 = \{y_3\}$, $Z_1=\{z_1, z_2\}$ and $Z_2=\{z_3\}$.

Let the deterministic formula $F_0$ be defined as:
$$
\begin{aligned}
    F_0 = &(y_1)\\
    &\land ((y_1\land x_1)\implies y_2) \land ((y_1\land \neg x_1)\implies y_2) \land (\neg y_1\implies y_2)\\
    &\land ((y_2\land x_2)\implies y_3) \land ((y_2\land \neg x_2)\implies y_3) \land ((\neg y_2\land x_2)\implies y_3) \land ((\neg y_2\land \neg x_2)\implies \neg y_3)\\
    &\land (\neg y_3)\\
\end{aligned}
$$

The formulas corresponding to oracle questions are:

$F_1 = (y_1 \lor z_1 \lor z_2) \land (\neg y_1 \lor \neg z_1) \land (\neg z_2 \lor y_1)$

$F_2 = (y_2 \lor z_3) \land (\neg y_2 \lor \neg z_3) \land (\neg y_2 \lor z_3)$

Variables $x_1$ and $x_2$ (representing the oracle answers for the first and second questions) are equivalent to the satisfiability of respective formulas $F_1$ and $F_2$.

To solve this DSAT problem, one must satisfy $F_0$. The first clause forces $y_1$ to be true. The first oracle question $F_1$ with $y_1$ set to true is satisfiable. This means that $x_1$ is true as well. The second line of $F_0$ implies that $y_2$ is true. The second oracle question is not satisfiable with $y_2$ set to true: $x_2$ is thus false. The third line of $F_0$ implies $y_3$ to be true. Yet the last line of $F_0$ is the clause $\neg y_3$; this DSAT problem is then not satisfiable.

\section{Main result}
This section aims to prove that the problem RD-$P$ is $\Delta_2^{\text{P}}$-complete when $P$ corresponds to Weighted SATisfiability, Integer Linear Programming or Knapsack. For each of these, the \textit{disjoint} property must be properly defined. These problems are described as follows:

\textbf{RD-WSAT}

Input: Boolean formulas $C_1, \dots, C_n$ over variables from a set $X$, integers $w_1, \dots, w_n$, integers $k$ and $t$.

For a truth assignment $T$, let $v(T) = \sum\limits_{i\;|\;T \text{ satisfies }C_i} w_i$. Two truth assignments are disjoint if they have no variable set to true in common. Let $OPT(j) = \max\limits_{T_1', \dots, T_j'\; \text{disjoint}} \; \sum\limits_i v(T_i')$.

Output: Does there exist $k$ disjoint truth assignments $T_1, \dots T_k$ so that: 
$$\forall\; j\leq k,\;\; OPT(j) - \sum_{i\leq j}v(T_i) \;\leq\; t $$

\vspace{0.5cm}

\textbf{RD-ILP}

Input: $A$ a $m\times n$ matrix, $c$ a vector of size $n$, $b$ a vector of size $m$, integers $k$ and $t$.

For a vector $x\in\{0,1\}^n$, let $v(x) = c \cdot x$. Let $\mathcal X = \{x\in\{0,1\}^n\;|\;Ax\leq b\}$ Two vectors $x$ and $x'$ are disjoint if they have no coordinate valued at 1 in common. Let $OPT(j) = \max\limits_{(x_1', \dots, x_j') \in \mathcal X^j\; \text{disjoint}} \; \sum\limits_i v(X_i')$.

Output: Does there exist $k$ vectors $(x_1, \dots, x_k)\in\mathcal X^k$ such that: 
$$\forall j\leq k\;\;, OPT(j) - \sum_{i\leq j}v(x_i)\; \leq \;t$$

\vspace{0.5cm}

\textbf{RD-KNASPACK}

Input: $(w_1, \dots, w_n)$, $(v_1, \dots, v_n)$, $C$, $k$ and $t$ integers.

Let $N = \{1, \dots, n\}$. For a set $K\subseteq 2^N$, let $v(K) = \sum\limits_{i\in K}v_i$ and let $w(K) = \sum\limits_{i\in K}w_i$.

Let $\mathcal K = \{K\subseteq 2^N \;|\;w(K) \leq C\}$ and let $OPT(j) = \max\limits_{(K_1', \dots, K_j') \in \mathcal K^j\; \text{disjoint}} \sum_i v(K_i')$.

Output: Does there exist $k$ sets $(K_1, \dots, K_k)\in\mathcal K^k$ such that: 
$$\forall j\leq k\;\;, OPT(j) - \sum_{i\leq j}v(K_i) \;\leq\; t$$

\vspace{0.5cm}

Because of \cref{thm:RDP_in_Delta}, all three of these problems are in $\Delta_2^{\text{P}}$. To show completeness, we reduce DSAT which is $\Delta_2^{\text{P}}$-complete to RD-WSAT; then we reduce RD-WSAT to RD-ILP, and RD-ILP to RD-KNAPSACK. Furthermore, even when only $k=2$ disjoint solutions are needed and $t=0$, all these problems are still $\Delta_2^{\text{P}}$-complete.

For any selection problem $P$, even if $P$ is NP-hard, one can not expect its robust disjoint counterpart RD-$P$ to be $\Delta_2^P$-hard. For example, the disjoint property may be defined to render the robust disjoint problem trivial. Consider a weighted SAT problem where two truth assignments are defined to be disjoint if they pick a different truth value for each variable. Under this definition, there cannot be three disjoint truth assignments, hence the resulting robust disjoint problem always has a no-answer whenever it asks for at least three disjoint solutions. As such, one can not expect RD-$P$ to be $\Delta_2^{\text{P}}$-complete even if $P$ is NP-hard.

\begin{theorem}
RD-WSAT is $\Delta_2^{\text{P}}$-complete, even with $k = 2$ and $t=0$.
\end{theorem}

\begin{proof}
To show hardness, we reduce the problem DSAT (proven $\Delta_2^{\text{P}}$-complete by \cite{Papadimitriou1984}) to RD-WSAT in which only two disjoint solutions are needed.

Given an instance of DSAT composed of the formulas $F_0, \dots, F_{k-1}$ over the variables sets $X, Y_1, \dots, Y_k, Z_1,, \dots, Z_{k-1}$, we first partition the clauses of $F_0$ into conjunctions $F_0^1, F_0^2, \dots, F_0^{k}$ as follows:
$F_0^i$ for $1 \leq i \leq k-1$ contains all clauses of $F_0$ which contain at least a variable from $\{x_{i-1}\}\cup Y_{i}$ and no variables from $\bigcup_{j>i}\{x_{j-1}\}\cup Y_{j}$.

In other words, $F_0^i$ contains all polynomial computations that can be made once receiving the answer $x_{i-1}$ to the $i-1$-th oracle question.

Consider the following set of boolean formulas $\phi = (C_i)$:
\begin{equation}
    \begin{aligned}
        \phi =(&\underbrace{F_0^1}_{C_1}, \underbrace{F_1}_{C_2}, \underbrace{(F_1 \iff x_1)}_{C_3},\\
              &\underbrace{F_0^2}_{C_4}, \underbrace{F_2}_{C_5}, \underbrace{(F_2 \iff x_2)}_{C_6},\\
              &\dots,\\
              &\underbrace{F_0^{k-1}}_{C_{3k-5}}, \underbrace{F_{k-1}}_{C_{3k-4}}, \underbrace{(F_{k-1} \iff x_{k-1})}_{C_{3k-3}},\\
              &\underbrace{F_0}_{C_{3k-2}})
    \end{aligned}
\end{equation}
Let weights $w_i = 2^{3k-2-i}$ for all $1\leq i\leq 3k-2$: weights are decreasing by a factor 2 between $C_i$ and $C_{i+1}$.
So, to maximize the sum of weights of satisfied formulas, solving formula $C_i$ is more important than solving all other formulas $C_j$ with $j>i$. Intuitively, formulas $(C_i)$ must be solved in order of increasing $i$ to maximize the sum of weights of satisfied formulas, thus following the order of the computation process of a DSAT problem.

Remark that the last bit of the optimal value of this weighted SAT formula $\phi$ is equivalent to the answer of the DSAT problem. To obtain the value of this last bit, we further modify the SAT formulas and the weights into the following RD-WSAT instance $((C_i'), (w_i'), k=2, t=0)$.

The trick we propose is to add three new variables $a, b$ and $c$. Variable $a$ will control if $\phi$ must be solved; variables $b$ and $c$ are ``rewards'', where the reward for $b$ is greater than the reward for $c$ and only one may be taken by a truth assignment. A truth assignment that maximizes the sum of weights of satisfied formulas will choose $a$, solve $\phi$ and if the original DSAT problem is satisfiable, then only $c$ may be chosen. Otherwise, either $b$ or $c$ may be taken. A second disjoint truth assignment cannot pick $a$ and may pick only reward $b$. As such, if the original DSAT problem is satisfiable, there is a pair of truth assignments that take both rewards. Otherwise, the first solution greedily takes rewards $b$ which prevents the second solution from taking it, while both rewards could have been taken if the first solution took $c$ instead of $b$. Formally:

We multiply all weights by $2^3$ and add the disjunction $(\dots \lor \neg a)$ to all formulas.

We add a clause $(a)$ with weight $2^{3k+1}$.

We add the formula $(b \implies \neg c)\land(c\implies \neg b)\land(b \implies (\neg a \lor \neg F_0))\land(c \implies \neg a)$ with weight $2^2$, the formula 
$(b)$ with weight $2^1$, and the formula $(c)$ with weight $2^0$.

With these transformations, we obtain the set of formulas $\phi' = (C_i') $:
\begin{equation}
    \begin{aligned}
        \phi' = (&\underbrace{(a)}_{C_0'}, \\
               &\underbrace{(F_0^0\lor \neg a)}_{C_1'}, \underbrace{(F_1\lor \neg a)}_{C_2'}, \underbrace{((F_1 \iff x_1)\lor \neg a)}_{C_3'},\\
               &\underbrace{(F_0^1\lor \neg a)}_{C_4'}, \underbrace{(F_2\lor \neg a)}_{C_5'}, \underbrace{((F_2 \iff x_2)\lor \neg a)}_{C_6'},\\
               &\dots,\\
               &\underbrace{(F_0^{k-2}\lor \neg a)}_{C_{3k-5}'}, \underbrace{(F_{k-1}\lor \neg a)}_{C_{3k-4}'}, \underbrace{((F_{k-1} \iff x_{k-1})\lor \neg a)}_{C_{3k-3}'},\\
               &\underbrace{(F_0\lor \neg a)}_{C_{3k-2}'},\\
               &\underbrace{((b \implies \neg c) \land (c\implies \neg b) \land (b \implies (\neg a\lor \neg F_0)) \land (c \implies a))}_{C_{3k-1}'},\\
               &\underbrace{(b)}_{C_{3k}'},\\
               &\underbrace{(c)}_{C_{3k+1}'})
    \end{aligned}
\end{equation}

Let $w_i' = 2^{3k+1-i}$ for $0\leq i \leq 3k+1$ be weights corresponding to the formulas $(C_i')$.
The constructed RD-WSAT instance asks if there exist two disjoint truth assignments so that the regret is at most zero.

Observe that if variable $a$ is assigned false, then all formulas $C_1'$ to $C_{3k-2}'$ are true. Since weights are binary, an optimal solution must always prioritize solving this set of formulas left to right.

\textbf{If the original DSAT has a yes-answer}, an optimal truth assignment $\hat X_1$ of this weighted formula picks $a$, solves $F_0$ then picks $c$. The formulas satisfied are $C_0'$, $C_{3i+1}'$ and $C_{3i+3}'$ for $0\leq i \leq k-2$, some of the oracle requests $C_{3i+2}'$, $C_{3k-2}'$, $C_{3k-1}'$ and $C_{3k+1}'$.
A second optimal truth assignment $\hat X_2$ disjoint from $\hat X_1$ picks $(\neg a)$ then picks $b$. All formulas except $C_0'$ and $C_{3k+1}'$ are satisfied. 

Consider a pair of optimal disjoint truth assignments $\hat T_1$ and $\hat T_2$. Variable $a$ must be taken in one of these two -- say in $\hat T_1$. $\hat T_2$ has no interest in picking any of the variables outside of $b$ and $c$ as these do not influence the satisfiability of any formulas as $\neg a$ is decided. $\hat T_1$ may then choose independently variables outside of $b$ and $c$ to maximize the sum of its satisfied formulas; thus $\hat T_1$ solves formulas $C_{3i+1}'$ and $C_{3i+3}'$ for $0\leq i \leq k-2$, some of the oracle requests $C_{3i+2}'$, $C_{3k-2}'$. It is preferable for both truth formulas to satisfy $C_{3k-2}'$; this enforces $\hat T_1$ to pick $c$ and $\hat T_2$ to pick $b$. 

In summary, $\hat X_1$ and $\hat T_1$ satisfy the same formulas; $\hat X_2$ and $\hat T_2$ as well. Thus, the constructed RD-WSAT instance has a yes-answer. 

\textbf{If the original DSAT has a no-answer}, an optimal truth assignment $\hat X_1$ picks $a$, solves clauses $C_1'$ to $C_{3k-3}'$ as best as it can but fails to solve $C_{3k-2}'$. It then satisfies $C_{3k-1}'$ and $C_{3k}'$ by picking $b$. A second optimal truth assignment $\hat X_2$ disjoint from $\hat X_1$ is unable to pick $a$, $b$ (as these variables were picked by $\hat T_1$) and $c$ (to satisfy $C_{3k-1}'$).  
A better solution for the pair would have been for $\hat X_1$ to pick $c$ instead of $b$; this enables $\hat X_2$ to picks $b$ and the pair of solution has satisfied one more formula $C_{3k+1}'$. Yet in doing so, $\hat X_1$ is no longer optimal. Thus, the constructed RD-WSAT instance has a no-answer.

In conclusion: the original DSAT problem has a yes-answer if and only if the regret in constructed RD-WSAT is non-zero; so RD-WSAT is $\Delta_2^{\text{P}}$-hard.
\end{proof}

Remark that the previous construction does not guarantee that the formulas of $\phi'$ are in conjunctive normal form (CNF). The following shows how to get an equivalent RD-WSAT in CNF.

\begin{theorem}
Let $(\phi = (C_i)$, $(w_i), k=2, t)$ be a RD-WSAT instance with $(C_i)$ being any boolean formulas. Then there exists $\phi' = (C_i')$ so that the RD-WSAT instance $(\phi', (w_i), k=2, t)$ has a yes-answer iff $(\phi, (w_i))$ has a yes-answer and so that for any $i$, $C_i'$ is a conjunction of clauses, \textit{i.e.}, $C_i'$ is in CNF.
\end{theorem}

    Each formula $C_i$ can be transformed into an equisatisfiable, \textit{i.e.}, satisfiable iff the original formula is satisfiable, CNF formula using Tseitin transformation (\cite{Tseitin1983}). Such a transformation creates new variables for each sub formulas, and add clauses that force equivalence between the created variable and the corresponding sub formula.

    This transformation may not be applied directly in our case, as RD-WSAT requires two disjoint truth assignments; consider the following toy example boolean formula $(x_1 \lor x_2)$ which can be satisfied by two disjoint truth assignments. Applying Tseitin transformation, one obtains the equisatisfiable formula $(z_0)\land (\neg z_0 \lor x_1 \lor x_2) \land (\neg x_1 \lor z_0) \land (\neg x_2 \lor z_0)$; yet there is no pair of disjoint truth assignments satisfying this formula, as the new variable $z_0$ is required to be true for the formula to be satisfied. The following construction aims to circumvent this issue by duplicating the initial formula.

\begin{proof}
    
    Duplicate each formula $C_i$ into $C_i\lor D_i$ where $D_i = C_i$. Tseitin transformation can then be applied to $C_i$, resulting in an equisatisfiable CNF formula $(z_{C_i}) \land \alpha$ with $z_{C_i}$ being a new variable and $\alpha$ a boolean formula in CNF; similarly, Tseitin transformation can be applied to $D_i$, resulting in CNF $(z_{D_i}) \land \beta$ with a new variable $z_{D_i}$ and with $\beta$ a formula in CNF. The following formula $C_i'$ is in CNF: 
    $$C_i' = (z_{C_i}\lor z_{D_i})\land (\neg z_{C_i} \olor \alpha) \land (\neg z_{D_i} \olor \beta)$$ 
    where $(\neg z_{C_i} \olor \alpha)$ denotes CNF formula resulting in adding disjunction $(\neg z_{C_i} \lor \dots)$ to all clauses of $\alpha$.

    For any disjoint pair of truth assignments $T_1', T_2'$ for $\phi'$, the pair of truth assignments $T_1, T_2$ resulting from only having variables present in $\phi$ is also disjoint. For any formula $C_i'$ satisfied by $T_j'$, formula $C_i$ is satisfied by $T_j$. 

    For any disjoint pair of truth assignments $T_1, T_2$ for $\phi$, construct $T_1', T_2'$ for $\phi'$ as follows: all assignments in $T_j$ are also in $T_j'$. For $T_1'$, the new variables of $(z_{C_i}) \land \alpha$ introduced by Tseitin transformation are set to true if their corresponding sub formula is true in $\phi$. Similarly, the new variables of $(z_{D_i}) \land \beta$ introduced by Tseitin transformation are set to true if their corresponding sub formula is true in $\phi$. $T_1'$ and $T_2'$ are disjoint and for any formula $C_i$ satisfied by $T_j$, formula $C_i'$ is satisfied by $T_j'$. 
\end{proof}

\begin{theorem}\label{thm:RD_ILP_complete}
    RD-ILP is $\Delta_2^{\text{P}}$ complete, even with $k = 2$ and $t=0$.
\end{theorem}

\begin{proof}

    We reduce RD-WSAT to RD-ILP, where the RD-WSAT instance requires $k = 2$ disjoint solutions, asks if the regret is at most $t=0$ and is assumed to have all its formulas in CNF.
    
    \textbf{Construction of the RD-ILP instance}
    
    Let $((C_1, \dots, C_n), (w_1, \dots, w_n), k=2, t=0)$ be a RD-WSAT instance, with each formula $C_j = \land_{m=1}^M C_{j,m}$ in CNF. We suppose without loss of generality, as clauses may be duplicated, that there are exactly $M\in\mathbb N$ clauses in each formula $C_i$.

    If literal $v_i$ is present in clause $C_{j,m}$ we write $v_i \in C_{j,m}$; similarly, if $\neg v_i$ is present in clause $C_{j,m}$ we write $(\neg v_i) \in C_{j,m}$.

    For each variable $v_i$ in $(C_j)$, create an ILP variable $x_i$; this variable will be 1 if $v_i$ is true, and 0 otherwise.
    For each clause $C_{j,m}$ of the formula $C_j$, create two ILP variables $y_{j,m}$ and $y_{j,m}'$, and for each formula $C_j$, create two ILP variables $z_j$ and $z_j'$. If variable $y_{j,m}$ or variable $y_{j,m}'$ is 1, then the corresponding clause $C_{j,m}$ is satisfied. If variable $z_j$ or variable $z_j'$ is 1, then formula $C_j$ has all of its $M$ clauses satisfied.

    Consider the following integer linear program where all variables are constrained to be in $\{0,1\}$.

    $$\max \sum_j w_j (z_j + z_j')$$
    s.t. 
    $$\forall j, m\; \sum_{i\;|\;v_i \in C_{j,m}}x_i \;\;\;+  \sum_{i\;|\;(\neg v_i) \in C_{j,m}}1-x_i \geq y_{j,m}$$
    $$\forall j, m\; \sum_{i\;|\;v_i \in C_{j,m}}x_i \;\;\;+  \sum_{i\;|\;(\neg v_i) \in C_{j,m}}1-x_i \geq y_{j,m}'$$
    $$\forall j\;\; \sum_{m}y_{j,m} \geq M z_{j} $$
    $$\forall j\;\; \sum_{m}y_{j,m}' \geq M z_{j}' $$
    $$\forall j\;\;z_j + z_j' \leq 1$$

    The following shows that the RD-ILP problem, based on the previous linear program, which asks for $k = 2$ disjoint solutions with regret at most $t=0$, has a yes-answer if and only if the original RD-WSAT instance has a yes-answer.

    \textbf{Proof of reduction}

    For a truth assignment $T$, let $V(T) = \sum\limits_{i\;|\;C_i\text{ satisfied by }T} w_i$. For a valuation $x$ of all the ILP variables, let $V(x) = \sum_j w_j (z_j + z_j')$ be the objective value of the ILP. Let us write the previous constraints in matrix form as $Ax \leq b$.

    If $T_1$ and $T_2$ are two disjoint truth assignments for the RD-WSAT problem, then there exists $x_1$ and $x_2$ disjoint vectors verifying $Ax_1 \leq b$ and $Ax_2 \leq b$ for the constructed linear program. True variables in $T_1$ (respectively $T_2$) are set to 1 in the linear program; for each clause $C_{j,m}$ satisfied by $T_1$ (respectively $T_2$) the corresponding variable $y_{j,m}$ (respectively $y_{j,m}'$) is set to 1. For each formula $C_j$ satisfied by $T_1$ (respectively $T_2$) the corresponding variable $z_{j}$ (respectively $z_{j}'$) is set to 1. Clearly, $V(T_1) = V(x_1)$ and $V(T_2) = V(x_2)$. 
    
    Reciprocally, if $x_1$ and $x_2$ are two disjoint vectors for the constructed RD-ILP problem, the corresponding truth assignments $T_1$ and $T_2$ are disjoint and satisfy $V(T_1) \geq V(x_1)$ and $V(T_2) \geq V(x_2)$.

    Hence, one can construct a yes-answer of any of the two instances from a yes-answer of the other instance.
\end{proof}

\begin{lemma}\label{lemma:equality_in_RD_ILP}
    A RD-ILP problem with constraints written as $Ax \leq b$ can be transformed in polynomial time into an equivalent RD-ILP problem with constraints $A'x = b'$.
\end{lemma}
\begin{proof}
    This can be done by adding \textit{slack variables}; to ensure that disjoint valid solutions stay disjoint, the slack variables are copied $k$ times.

    For inequality $\sum_{i} A_{j,i}x_i \leq b_j$, denote by $N_j = \big\lceil \log(\sum_{i} |A_{j,i}|) \big\rceil + 1$; create new slack variables $s_{j,d,m}\in\{0,1\}$ for $1\leq d\leq N_j$ and $1\leq m \leq k$. Transform the inequality into equality:  $$\sum_{i} A_{j,i}x_i + \sum_{\substack{1\leq m \leq k \\ \\ 0\leq d \leq N_j-1}} s_{j,d,m}2^d = b_j $$

\end{proof}

The following aims to reduce RD-ILP to RD-KNAPSACK. However, remark that for a knapsack problem, the empty set of items is always feasible; while the constraints $Ax = b$ of a linear program do not ensure feasibility.

\begin{lemma}\label{lemma:existing_disjoint_solutions_in_RD_ILP}
    A RD-ILP problem can be transformed in polynomial time into an equivalent RD-ILP problem which ensures the existence of at least $k$ disjoint solutions, and with constraints of the form $Ax = b$.
\end{lemma}

\begin{proof}
    RD-ILP is in the complexity class $\Delta_2^{\text{P}}$ as established in \cref{thm:RDP_in_Delta}; it may hence be reduced into a RD-WSAT problem, which may then be reduced into another RD-ILP problem using the reduction from \cref{thm:RD_ILP_complete}. With this reduction, observe that $x = 0$ is a valid solution and is disjoint from any solution of the ILP problem, and may hence be taken $k$ times. Then, \cref{lemma:equality_in_RD_ILP} may be applied to transform inequalities into equalities while preserving existing solutions.
\end{proof}

\begin{theorem}
    RD-KNAPSACK is $\Delta_2^{\text{P}}$-complete, even with $k = 2$ and $t=0$.
\end{theorem}

\begin{proof}
We reduce RD-ILP to RD-KNAPSACK, where the RD-ILP problem requires $k=2$ disjoint solutions and has a regret threshold $t = 0$, has equality constraints $Ax = b$ and ensures the existence of at least two disjoint feasible solutions. These conditions can be satisfied by applying \cref{lemma:existing_disjoint_solutions_in_RD_ILP}. The main idea of the reduction is the following: constraints $Ax = b$ can be transformed into a single equivalent constraint $\alpha \cdot x = \beta$, using a result by cite{Glover1975}. However, in a knapsack problem, the capacity constraint is of the form $\alpha \cdot x \leq \beta$. To bypass this issue, knapsack item profits also encode their weights with a high multiplier, so that a good knapsack solution must maximize the sum of weights of selected items and hence reach the equality.
    
    \textbf{Construction of the RD-KNAPSACK instance}

    Let the objective function of the linear program be $c\cdot x$.
    The constraints $Ax = b$ may be transformed at polynomial cost into a single equation with the same solution set, as proved by \cite{Glover1975}. Let us write this equation as $\alpha \cdot x = \sum_i \alpha_i x_i = \beta$. 

        Let $M = 4 \sum_i |c_i| + 1$.

    For each variable $x_i$ of the linear program, create one item $o_i$ of weight $w_i = \alpha_i$ and value $v_i = c_i + M \alpha_i$. Let $\beta$ be the capacity of the knapsack. Picking item $o_i$ corresponds to assigning the linear programming variable $x_i$ to 1 and vice versa. 
    
    The constructed RD-KNAPSACK instance requires $k=2$ disjoint solutions and asks if the regret is at most $t=0$.
    
    \textbf{Proof of reduction}

    For a set of items $K$, we write $v(K) = \sum_{i \in K} v_i$ and $w(K)= \sum_{i \in K} w_i$.

    Let $x\in\{0,1\}^n$ such that $\alpha \cdot x = \beta$. Then the corresponding knapsack solution, \textit{i.e.}, picking item $o_i$ if the variable $x_i = 1$, has weight exactly $\beta$ and profit $M\beta + c\cdot x$.

    If a set of items $K$ has profit at least $M\beta$ and at most $M\beta+M-1$ then the corresponding linear programming solution $x$, in which $x_i = 1$ iff item $o_i\in K$, verifies $\alpha \cdot x = \beta$. 

    If a set of items $K$ is feasible, \textit{i.e.}, verifies $w(K) \leq \beta$ then $v(K) = \sum_{i\in K}(M\alpha_i + c_i) < M\beta + M$.

    \textbf{Let us suppose that the original RD-ILP problem has a yes-answer.}

    Then there are two disjoint vectors $x_1$ and $x_2$ so that:
    \begin{itemize}
        \item $\alpha \cdot x_1 = \alpha \cdot x_2 = \beta$
        \item $c\cdot x_1 = \max\limits_{x\;|\;\alpha\cdot x = \beta} c\cdot x$
        \item $c\cdot (x_1 + x_2) = \max\limits_{\substack{(x,x') disjoint\\\alpha\cdot x = \alpha \cdot x' = \beta}} c\cdot (x+x')$
    \end{itemize} 
    Let $K_1$ and $K_2$ be the sets of items corresponding to $x_1$ and $x_2$. $K_1$ and $K_2$ are both feasible as $w(K_1) = \alpha \cdot x_1 = \alpha \cdot x_2 = \beta$, and are disjoint.

    We show first that $v(K_1) = \max\limits_{K_1'\;|\;w(K_1') \leq \beta} v(K_1')$.

    Since $\alpha \cdot x_1 = \beta$, remark that $v(K_1)\geq M\beta$. Suppose that $K_1$ is not optimal. Then there exists $K_1'$ feasible with $v(K_1') > v(K_1)\geq M\beta$. Moreover, $ v(K_1') \leq M\beta+ M - 1 $ as $K_1'$ is feasible. So $w(K_1') = \beta$, and thus its corresponding vector $x_1'$ verifies $\alpha \cdot x_1' = \beta$ and $v(K_1') = c \cdot x_1' + M\beta > c \cdot x_1 + M\beta$ hence $c \cdot x_1' > c \cdot x_1$ which is a contradiction.

    Next, we show $v(K_1) + v(K_2) = \max\limits_{\substack{K_1', K_2' \text{ feasible}\\\text{and disjoint}}} v(K_1') + v(K_2')$.

    Let $K_1', K_2'$ disjoint and feasible, maximizing $v(K_1')+v(K_2')$ and so that $v(K_1') + v(K_2') > v(K_1) + v(K_2)$. Because the RD-ILP problem has $k=2$ disjoint solutions, their corresponding sets of items are disjoints and each has profit at least $M\beta$, and thus $v(K_1')+v(K_2')\geq 2M\beta$. As $M = 4 \sum_i |c_i| + 1$, $v(K_1') + v(K_2') < 2M\beta + M$. Thus $w(K_1') = w(K_2') = \beta$.
    The corresponding vectors $x_1'$ and $x_2'$ of $K_1'$ and $K_2'$ respectively are disjoint, satisfy $\alpha \cdot x_1' = \alpha \cdot x_2' = \beta$ and thus $c \cdot x_1' + c \cdot x_2' > c \cdot x_1 + c \cdot x_2$, which is a contradiction.

    So the constructed RD-KNAPSACK has a yes-answer.

    \vspace{0.5cm}

    \textbf{Let us suppose that the constructed RD-KNAPSACK has a yes-answer.}

    Then there are two disjoint set of items $K_1$ and $K_2$ so that:
    \begin{itemize}
        \item $w(K_1) \leq \beta$ and $w(K_2)\leq \beta$.
        \item $v(K_1) = \max\limits_{{K_1' \;|\;w(K_1') \leq \beta }} v(K_1')$
        \item $v(K_1) + v(K_2) = \max\limits_{\substack{K_1', K_2' \text{ feasible}\\ \text{and disjoint}}} v(K_1') + v(K_2')$
    \end{itemize} 
    The RD-ILP instance is supposed to have at least 2 disjoint feasible solutions (verifying $\alpha \cdot x = \beta$), so their corresponding set of items both have value at least $M\beta$. Hence, $w(K_1) = w(K_2) = \beta$.

    Let $x_1$ and $x_2$ be the vectors corresponding to $K_1$ and $K_2$ respectively; they satisfy $\alpha \cdot x_1 = \alpha \cdot x_2 = \beta$ and are disjoint.

    First, we show that $c\cdot x_1 = \max\limits_{x\;|\;\alpha\cdot x = \beta} c\cdot x$.

    If there exists $x_1'$ such that $\alpha \cdot x_1' = \beta$ and $c\cdot x_1' > c\cdot x_1$, then let $K_1'$ be its corresponding set of items. Then $v(K_1') = M\beta + \alpha \cdot x_1' > M\beta + \alpha \cdot x_1 = v(K_1)$ which is a contradiction. So $x_1$ is optimal.

    Then, we show that $c\cdot (x_1 + x_2) = \max\limits_{\substack{(x_1',x_2') \text{ disjoint}\\\alpha\cdot x_1' = \alpha \cdot x_2' = \beta}} c\cdot (x_1'+x_2')$.

    If there exists $x_1', x_2'$ disjoint such that $\alpha \cdot x_1' = \alpha \cdot x_2' = \beta$ and $c\cdot x_1' + c\cdot x_2' > c\cdot x_1 + c\cdot x_2$, then let $K_1'$ and $K_2'$ be their corresponding sets of items. Then $v(K_1) + v(K_2) = 2M\beta + c\cdot x_1' + c\cdot x_2' > 2M\beta + c\cdot x_1 + c\cdot x_2 = v(K_1) + v(K_2)$, which is a contradiction; hence the pair $x_1, x_2$ is optimal.

    So the RD-ILP instance has a yes-answer.
    
\end{proof}

\section{Concluding remarks}

Problems RD-WSAT, RD-ILP and RD-KNAPSACK were shown to be complete in $\Delta_2^{\text{P}}$. The natural extension is to study the complexity of RD-$P$ for any problem $P$. RD-$P$ can however be trivial even if $P$ is NP-hard, so other assumptions are needed to establish its $\Delta_2^{\text{P}}$-hardness. A possible assumption could be that functions $OPT(1)$ and $OPT(2)$ are $\text{OptP}$-complete and \textit{independent}, in that knowing the computation of one does not help with the computation of the other.

Another difficulty in proving RD-$P$ to be $\Delta_2^{\text{P}}$-complete for some problem $P$ using the same methods as used in this paper is that one needs to use reductions between optimization functions rather than the better known reductions between decision problems. Several of such reductions may be found in \cite{GasarchKR95}.

An interesting avenue of research is to study algorithms that compute, approximate or bound optimization functions in the class $F\Delta_2^{\text{P}}$, \textit{i.e.}, the class of functions that can be computed in polynomial time with a NP oracle.

\bibliographystyle{plain}
\bibliography{refs} 

\end{document}